\documentclass[conference]{IEEEtran}
\IEEEoverridecommandlockouts
\usepackage{cite}
\usepackage{amsmath,amssymb,amsfonts}
\usepackage{algorithmic}
\usepackage{graphicx}
\usepackage{textcomp}
\usepackage{xcolor}
\usepackage{subfigure, amsmath, epsfig, multicol, multirow}
\usepackage[hidelinks]{hyperref}

\def\BibTeX{{\rm B\kern-.05em{\sc i\kern-.025em b}\kern-.08em
    T\kern-.1667em\lower.7ex\hbox{E}\kern-.125emX}}
\begin{document}

\title{LC-Beating: An Online System for Beat and Downbeat Tracking using Latency-Controlled Mechanism\\
}


\author{ 
\IEEEauthorblockN{
Xinlu Liu\textsuperscript{\rm 1}, 
Jiale Qian\textsuperscript{\rm 1}, 
Qiqi He\textsuperscript{\rm 1}
Yi Yu\textsuperscript{\rm 2}
\IEEEauthorrefmark{2} and 
Wei Li\textsuperscript{\rm 1,3}
\IEEEauthorrefmark{2}
\thanks{\IEEEauthorrefmark{2} Yi Yu and Wei Li are the corresponding author. Source code is available at \url{https://github.com/meteroad/LC-beating}.}
}\\

\textsuperscript{\rm 1}School of Computer Science and Technology, Fudan University, Shanghai, China \\
\textsuperscript{\rm 2}Digital Content and Media Sciences Research Division, National Institute of Informatics (NII), Tokyo, Japan \\
\textsuperscript{\rm 3}Shanghai Key Laboratory of Intelligent Information Processing, Fudan University, Shanghai, China \\
\tt\small xinluliu21@m.fudan.edu.cn, {\{jlqian20, heqq20\}@fudan.edu.cn}, \\{\tt\small yiyu@nii.ac.jp}, {\tt\small weili-fudan@fudan.edu.cn}
}
\maketitle

\begin{abstract}
Beat and downbeat tracking is to predict beat and downbeat time steps from a given music piece. Some deep learning models with a dilated structure such as Temporal Convolutional Network (TCN) and Dilated Self-Attention Network (DSAN) have achieved promising performance for this task. However, most of them have to see the whole music context during inference, which limits their deployment to online systems. In this paper, we propose \emph{LC-Beating}, a novel latency-controlled (LC) mechanism for online beat and downbeat tracking, in which the model only looks ahead a few frames. By appending limited future information, the model can better capture the activity of relevant musical beats, which significantly boosts the performance of online algorithms with limited latency. Moreover, \emph{LC-Beating} applies a novel real-time implementation of the LC mechanism to TCN and DSAN. 
The experimental results show that our proposed method outperforms the previous online models by a large margin and is close to the results of the offline models. 
\end{abstract}


\section{Introduction}
Beat refers to the periodic moment tapped by humans while listening to music, and downbeat is the first beat of a bar. The recognition of beat and downbeat sequences reflects the rhythm characteristic of the music, which can be used as a pre-processing technique for some other music information retrieval (MIR) tasks such as music transcription, music structure analysis, and automatic music accompaniment.
\cite{transcription1, transcription2}, \cite{structure1}, \cite{accompaniment}

In recent years, deep neural networks have achieved promising results in beat and downbeat tracking tasks. The mainstream deep learning methods currently are networks with multi-layer dilated structures, including Temporal Convolutional Network (TCN) \cite{bock2020, bock2019, davies2019, hung2022}, and Dilated Self-Attention Network (DSAN) \cite{22Zhao}. The dilated structures involved in these algorithms enable the large receptive field and can better perceive the interval of beats and downbeats. However, the unbearable latency caused by the non-causal dilated structure makes the deployment of these algorithms into streaming scenes difficult.

Some methods have been proposed for online beat and downbeat tracking. Sliding-window strategy converts the task into a local offline problem \cite{accompaniment, autoannot, obtain}. However, the setup of sliding windows will cause an inability to make use of long contextual information and lead to discontinuities in predictions. Heydari et al. \cite{22Heydari} proposed a particle filter to infer beat and downbeat positions online from the activation functions, which are output from a pre-trained causal Convolutional Recurrent Neural Network (CRNN). 
However, a music note is usually modeled as a 4-stage process: attack, decay, sustain, and release (ADSR). If a strict causal model is applied, the ADSR envelopes of some notes can not be perceived, which may lead to a degradation in performance. 


Zhang et al. \cite{zhang2016highway} first proposed a latency-controlled mechanism on BLSTM architecture, in which the model looks ahead a fixed number of frames instead of seeing the whole utterance for speech recognition. It has been demonstrated that it can improve the performance of online speech processing tasks \cite{xue2017improving, huang2019utterance} by introducing low latency during inference. However, the exploration of the LC mechanism in online music signal processing tasks such as beat tracking can be further extended.


In this paper, we construct causal beat tracking baseline models adapted from two dilated deep neural network (DDNN) based architectures, TCN and DSAN, and explore the method to improve the performance of these two models during online decision-making.
Inspired by the previous latency-controlled models, we propose \emph{LC-Beating} method for online beat and downbeat tracking. \textit{LC-Beating} is applied on the mentioned DDNN architectures, which can be denoted as LC-TCN and LC-DSAN. During online inference, the past history can be efficiently processed by the dilated structure, and future information is also appropriately covered by the controlled latency. We compare the performance of LC-TCN and LC-DSAN with different latencies introduced by the LC mechanism. The results of the ablation study show that the performance gets better when the latency is larger. We also examine the performance of LC-TCN with a relatively small latency over different datasets, finding that the metrics of beat and downbeat tracking outperform the causal model and are close to offline methods. When compared to existing online beat and downbeat tracking methods, the proposed LC-TCN and LC-DSAN achieve relatively higher performance with faster speed.

\section{Related work}

\subsection{Beat and Downbeat Tracking}

There has been a long history of beat and downbeat tracking research. Ellis et al. \cite{ellis2007beat} proposed a simple and effective method for beat tracking, in which a transition cost function was introduced and dynamic programming was used to find the best-scoring set of beat times. Peeter et al. \cite{peeters2009beat} introduced a machine-learning-based technique to estimate the most discriminative beat template. 

In recent years, data-driven approaches based on deep neural networks achieved promising performance in this task, which also avoids the complexity of hand-crafted features. B{\"o}ck et al. \cite{bock2011enhanced} proposed a BLSTM-based method to learn the beat activation function from the log magnitude spectrogram. Temporal Convolutional Network (TCN) has been proposed \cite{davies2019} and becomes a dominant structure for beat and downbeat task \cite{bock2020, bock2019} with better performance and fewer parameters. In addition, some attention-based methods \cite {hung2022, 22Zhao} have been proposed, achieving SOTA results on the offline task. 

\subsection{DNN Methods for Online Audio Signal Processing}
The DNN-based methods of online audio signal processing can be mainly grouped into two categories: i) model perspective: to design a causal model, ii) training perspective: to introduce more context information.

For the first category, Oord et al. \cite{oord2016wavenet} proposed Wavenet, a fully probabilistic and autoregressive model, which can be applied to the text-to-speech task. 
Pandey et al. \cite{pandey2019tcnn} proposed Temporal Convolutional Neural Network for real-time speech enhancement, which adapted TCN into a causal pattern. For the second category, previous works \cite{zhang2016highway, chen2021developing} demonstrate that introducing future information can achieve better performance for online speech recognition systems. Chunk-wise methods \cite{wu2020streaming, shi2021emformer} segment the input into several relatively small chunks and model on these chunks, achieving performance improvement in a low latency scenario.

\begin{figure}[t]
\centering
\includegraphics[width=1.\linewidth]{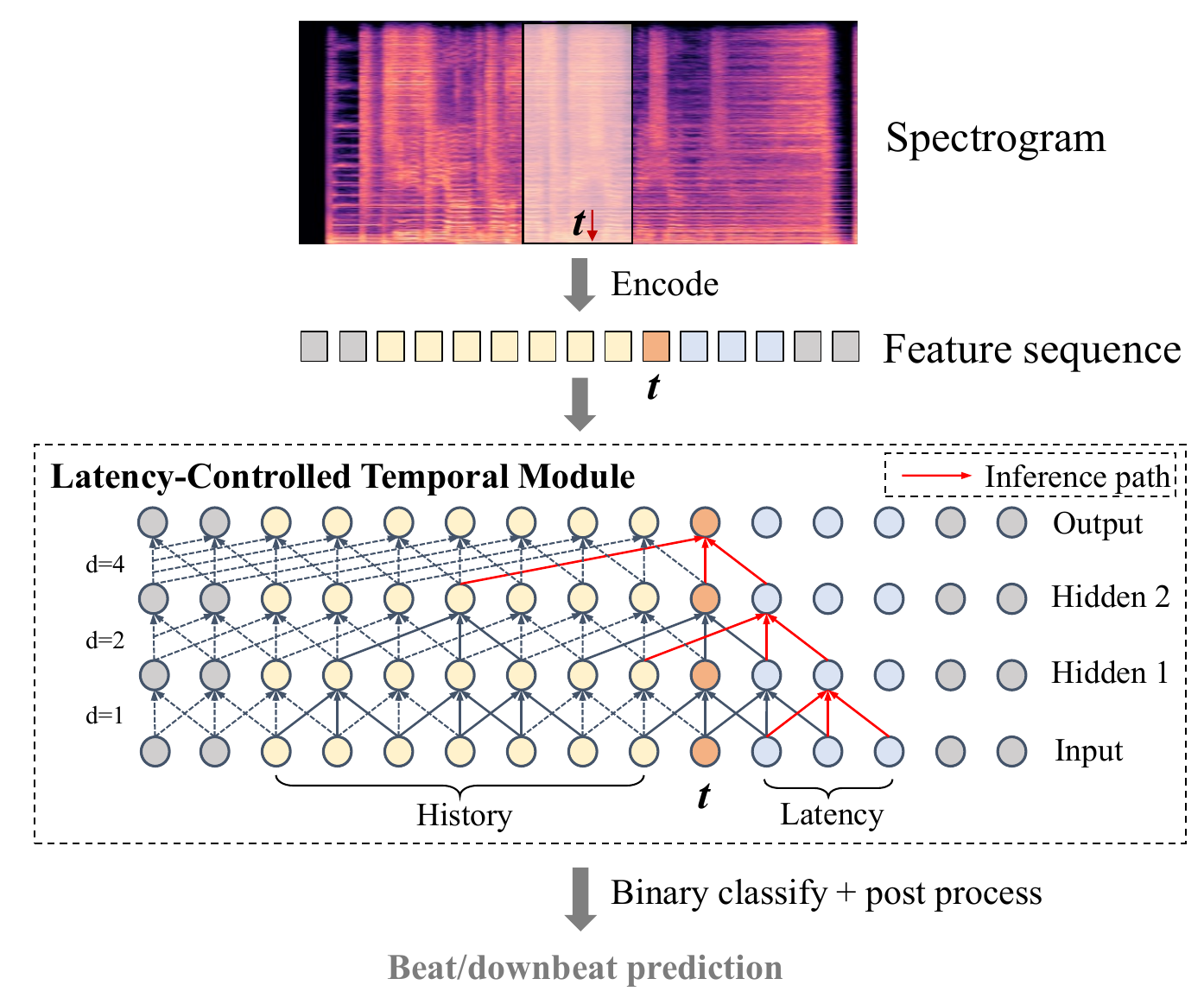}
\caption{Architecture for the latency-controlled online beat and downbeat tracking task.}
\label{fig:architecture}
\end{figure}

\section{Method}
In this section, we first introduce the architecture of the beat and downbeat tracking model employed in this paper. We then describe the proposed latency-controlled mechanism and elaborate on its implementation in TCN and DSAN models, respectively.
\subsection{Architecture}
The beat and downbeat tracking model generally consists of three parts: feature encoder part, temporal processing part and post-processing part as shown in Fig \ref{fig:architecture}. In this paper, we use the joint training architecture proposed by B{\"o}ck et al. \cite{bock2020} as the overall pipeline while removing the tempo classification branch. 

Short-Time Fourier Transform (STFT) spectrogram is first obtained from the input audio signal. We first put the spectrogram into three successive convolutional layers to extract the feature map. Each convolutional layer is followed by a maxpooling layer, an activation function and a dropout module. The kernel size of the first and the third 2D-convolutional layers is set to (3, 3), which requires the latency of two future frames for inference. The kernel size of the second convolutional layer is set to (1, 12) to extract features along the frequency dimension.

The feature map is sent to the latency-controlled temporal module (LCTM), in which the latency-controlled mechanism is applied on two dilated-based backbones, TCN and DSAN. For the inference of the frame $t$, 
LCTM looks back at a wide range and looks ahead a short distance in each layer to control latency.
The details of LCTM will be further explained in the next subsection.


The output of the latency-controlled temporal module is then fed into a classification head with a linear layer and a sigmoid function to get output activation for each frame. 
In beat and downbeat tracking task, the output activation needs to be post-processed to get the final prediction. Most post-processing methods are only available for offline tasks. In this paper, we apply a simple peak-finding method (SPF) \cite{bock_librosa} to post-process the activation from the neural network. The positions of the peaks are determined by the maximum value, mean value and previous peak position inside a small sliding window. The look-ahead window size used in our experiment is set to 5 frames.

\subsection{Latency-Controlled Temporal Module}

In the models with the traditional dilated structure, the past information involved grows exponentially when the layer grows. In this way, the past information that includes the beat and downbeat patterns can be better captured with a large receptive field. However, we can not simply use this scheme for future information processing because it introduces unbearable latency which can not be applied to online services. Therefore, we propose to sample the right contextual frames with a certain latency step ($Ls$). Specifically, in each layer, the model looks ahead at a frame that is $Ls$ frames away from the current frame. The latency of this mechanism is linear with the number of layers, which can avoid excessive time delay of the system. When $Ls$ gets larger, the right receptive field is wider and the sampled future frames are more sparse.

A "tilted pyramid" structure is designed for the temporal module as shown in Fig. \ref{fig:architecture}. The solid arrow denotes the required calculation path for the $t$th frame, and the dotted arrow denotes the calculation path for the previous frames. The red arrow denotes the online inference path for the $t$th frame since the required node values are calculated and cached when inferring the previous frames. The start point of the red arrow is the data used for this round of operation. When the input feature at $t+latency$ arrives, the temporal network will update layer by layer along the inference path until exporting the activation of the $t$th frame. The total latency $Lt$ can be calculated as follows:
\begin{equation}
\label{eq-total-delay}
Lt = Ls \times N,
\end{equation}
in which $N$ represents the number of layers in the backbone model. The offsets of the sampled frames for the model with kernel size $k$ in layer $l$ are defined as $O_l=[-(k-2)\cdot 2^l, ... \,, -2^l,\,0,\, Ls]$, in which $Ls$ denotes the offset of the future sampled frame and the rest denote the offsets of sampled frames in the causal part. For the current frame $t$ in the layer $l$, we define a set $S_t$ to represent the frame indexes involved in the temporal processing 
which can be represented as $\{t+O_l[0], ... \ ,t+O_l[k-1]\}$. The output $T$ of the $l$th temporal processing layer for the $t$th frame is
\begin{equation}
T = F_l(x, S_t),
\end{equation}
where $x$ is the input feature sequence and $F_l$ denotes the kernel function of $l$th temporal processing layer.

\begin{figure}[t]
\subfigure[LC-TCN]{
\centering
\includegraphics[width=.8\linewidth, trim={.7cm .6cm .6cm .7cm}, clip]{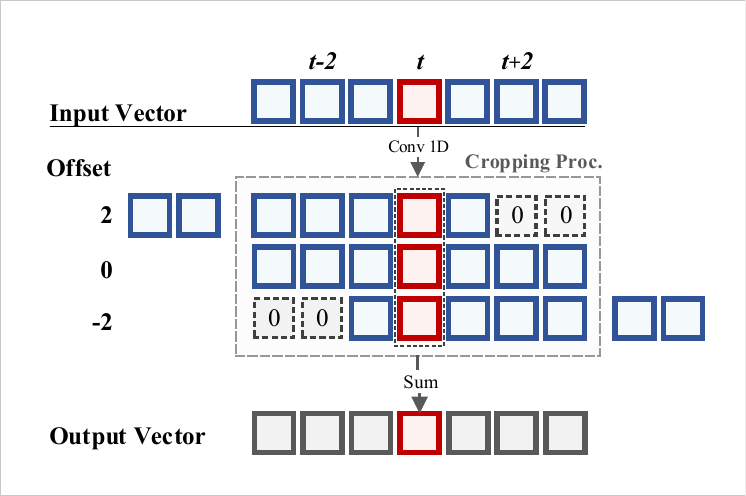}
\label{fig:LC-TCN}
}

\subfigure[LC-DSAN]{
\centering
\includegraphics[width=.9\linewidth, trim={.5cm .7cm .3cm .7cm}, clip]{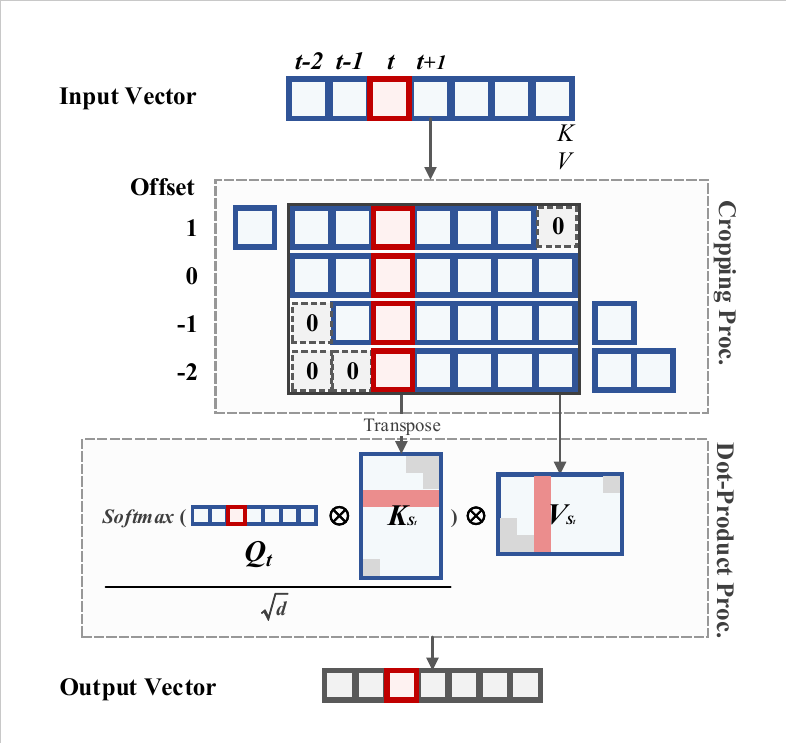}

\label{fig:transformer}
}
\caption{Schematic diagram for the implementation of LC mechanism.}
\end{figure}

\subsection{Implementation}
In this subsection, we will describe how the scheme is integrated based on TCN and DSAN respectively.
\subsubsection{Latency-Controlled Temporal Convolutional Network}
TCN is an effective beat and downbeat tracking architecture \cite{davies2019}, consisting of consecutive dilated convolutional layers with an exponentially growing dilation rate. 
Each dilated convolutional layer has two dilated convolutional blocks in parallel, and the dilation rate of one is twice that of the other.

The implementation of the LC mechanism on TCN can be seen from Fig. \ref{fig:LC-TCN}, the convolutional layer with the custom offset $O_l$ can be implemented using multiple convolution blocks with a temporal kernel size of 1. 
For a sampled frame with an offset $o_l$ before the current frame where the corresponding index is negative, the output of the convolution corresponding to the kernel will be panned $o_l$ steps to the right, as the vector with the offset of -2 shown in the figure. On the contrary, for a sampled frame with latency $o_r$ after the current frame where the index is positive, it will be panned $o_r$ frames to the left, as the vector with the offset of 2 shown in the figure.  The blank frames after shifting are filled with zeros. Finally, the outputs of all sampled frames are summed to update the value of the frame $t$.

\subsubsection{Latency-Controlled Dilated Self-Attention Network}

DSAN is a transformer-based architecture for beat and downbeat tracking \cite{22Zhao}. LC-DSAN consists of inflated dilated self-attention layers in series, in which the self-attention operation for frame $t$ can be defined as:
\begin{equation}
Attn(x, S_t) = softmax(\frac{Q_t\cdot K^T_{S_t}}{\sqrt{d}})V_{S_t},
\label{attn}
\end{equation}

\begin{equation}
\label{eq-attention}
Q_t=W_qx_t \quad K_{S_t} = (W_kx_j)_{j\in S_t} \quad V_{S_t} = (W_vx_j)_{j\in S_t},
\end{equation}
where $W_q$, $W_k$ and $W_v$ denote the linear matrices which transform the input feature sequence $x$ into query, key and value. $d$ denotes the inner dimension of the query and key.

Simply masking the attention weight calculated from Eq. (\ref{attn}) will lead to the problem of high calculation complexity that equals $O(n^2)$, in which $n$ denotes the sequence length. Therefore we utilize a more memory-efficient method, in which the cropping procedure is similar to LC-TCN. As shown in Fig. \ref{fig:transformer}, $K_s$ and $V_s$ are stitching matrices that are panned and concatenated based on the offsets of sampled frames in each head. Then attention score is operated over the changed arrays above, which only takes the complexity of $O(n)$.

\section{Experiments}
In this section, we first present the dataset and experimental setup employed in this study. Then we conduct a series of experiments and analyze the results.
\subsection{Datasets}
Six public datasets are used as seen datasets, including \textit{HJDB} \cite{HJDB}, \textit{Hainsworth} \cite{hainsworth}, \textit{RWC-Popular} \cite{rwc}, \textit{Ballroom} \cite{ballroom}, \textit{Beatles} \cite{beatles} and \textit{SMC} \cite{smc} datasets. They are trained and evaluated in an 8-fold evaluation manner. Approximately 28 hours of data are used for training and 4.7 hours are used for evaluating and testing for each fold. \textit{GTZAN} \cite{gtzan} dataset is used as an unseen dataset for testing only.

\subsection{Experimental Settings}
We downsample the audio to 16kHz. The short-time Fourier transform (STFT) spectrogram with a frequency range from 30hz to 17kHz is chosen as the input feature, where the window length is 512 and the hop length is 160 (0.01s per frame). A 30-second music clip with a random starting position is selected from each training music.

As for the model configuration, the  layer numbers of the temporal module for LC-TCN and LC-DSAN are set to 10 and 11 respectively to keep the consistency of the receptive field.
The kernel size in the causal part of the dilated structure is set to 5.
For TCN, the size of the feature map is set to 20. For DSAN, the feature map dimension is set to 64 and the head number for the transformer part is 8. The numbers of parameters for LC-TCN and LC-DSAN are 71,503 and 257,650 respectively. 
The SPF method with a latency of 5 frames is used as the post-processing method.

We use the target widening augmentation method for the adjacent temporal frames of beat and downbeat with a decay weight value of 0.5 following \cite{schluter2014improved}. Binary cross-entropy loss is chosen for model optimization. For the SMC dataset which has only beat annotations, the downbeat loss is masked off. We use 
the Adam optimizer \cite{adam} with the initial learning rate of $1e^{-3}$ ($5e^{-4}$ for CRNN reproduction experiment). If the evaluation metric doesn't grow for 20 epochs, it will reduce to half of the original value. The training batch size is set to 10. If the training reaches 250 epochs or the evaluation metric doesn't grow for 50 consecutive epochs, the training will stop.

We use F-Measure, CMLt and AMLt metrics in beat and downbeat tracking tasks with a tolerance of 70ms \cite{beatles}. They are all implemented using Madmom package \cite{madmom} in python. 
To calculate the real-time factors (RTFs) of the online models, we use the 11th 2.50GHz Intel(R) Core(TM) i7-11700 CPU.

\subsection{Results and Evaluation}
\subsubsection{Ablation study}

The latency ($lc$) introduced by the proposed LC mechanism will affect the performance of the system. Therefore we design an ablation study to evaluate the performance improvement of the model using different latency steps ($Ls$) on the unseen dataset \textit{GTZAN}. In this experiment, we select a random fold for training and validation. The results are shown in Table \ref{tab:latency_1}. The total latency of the backbone equals the number of latency steps times the number of layers. 

The first line refers to the baseline which uses a strict causal backbone model, in which each layer only uses past information. We first analyze the results of LC-TCN. When the latency step is 1, that is, each layer only looks at one right frame, the metrics of  beat and downbeat are relatively lower than the baseline. When the latency step reaches 2, the F1 score for both beat and downbeat outperforms the baseline model while the CMLt and AMLt become comparable. When the latency step is 4, all metrics significantly outperform the baseline model. Above them, the F1 score for the beat and downbeat reaches 82.73\% and 56.34\%. When the latency step reaches 8, the CMLt and AMLt metrics for beat slightly increase compared to the results of the 4-step condition. However, the metrics of downbeat have a noticeable improvement, among which CMLt and AMLt increase by about 5\%. When the latency step is 16, the F1 and CMLt metrics slightly outperform the offline model. In the meantime, the downbeat metrics also have a significant improvement.

For the LC-DSAN model, the metrics grow with latency in a similar way as the LC-TCN model. The difference is the metrics of the 2-step model are still below the metrics of the causal model. When the latency step reaches 16, the metrics of beat drop a bit while the F1 for the downbeat task increases. 

In general, the results of LC-DSAN are inferior to those of LC-TCN for the same latency step. It can be concluded that the proposed LC mechanism does not work well for the low-latency condition. But when the latency step reaches a stage, the proposed LC mechanism can significantly improve the performance based on TCN and DSAN for beat and downbeat tracking task.

\begin{table}[t]
\begin{center}
\caption{Results of the LC models with different latency on \textit{GTZAN} dataset. Ls refers to the latency step in each layer and F1 refers to F-Measure.} 
\begin{tabular}{c|c|c c|c c}
  \hline
 
   \multirow{2}{*}{$Ls$} & \multirow{2}{*}{Metrics} & \multicolumn{2}{c}{LC-TCN} & \multicolumn{2}{|c}{LC-DSAN} \\
                       & & Beat& Downbeat & Beat & Downbeat  \\
  \hline
    \multirow{3}{*}{-} & F1/\% & 81.71 & 55.25 & 80.25 & 52.48   \\
                         & CMLt/\% & 66.38 & 30.48 & 64.10 & 26.76  \\
                         & AMLt/\% & 73.49 & 50.65 & 71.22 & 44.90  \\
    \hline
    \multirow{3}{*}{1} & F1/\% & 80.75 & 54.30 & 78.68 & 48.83   \\
                         & CMLt/\% & 64.52 & 29.14 & 62.13 & 25.59  \\
                         & AMLt/\% & 71.71 & 48.38 & 69.04 & 40.89  \\
    \hline
    \multirow{3}{*}{2} & F1/\% & 81.87 & 55.32 & 78.97 & 49.14   \\
                         & CMLt/\% & 66.30 & 29.70 & 62.51 & 25.43   \\
                         & AMLt/\% & 73.72 & 49.16 & 69.43 & 40.84  \\
    \hline
    \multirow{3}{*}{4} & F1/\% & 82.73 & 56.34 & 80.91 & 52.99   \\
                         & CMLt/\% & 68.35 & 30.86 & 65.10 & 29.89  \\
                         & AMLt/\% & 75.94 & 50.86 & 71.93 & 44.81  \\
    \hline
    \multirow{3}{*}{8} & F1/\% & 82.73 & 58.47 & 81.27 & 54.40  \\
                         & CMLt/\% & 68.43 & 35.67 & 66.00 & 33.33 \\
                         & AMLt/\% & 76.06 & 55.12 & 74.19 & 48.61 \\
    \hline
    \multirow{3}{*}{16} & F1/\% & 83.89 & 59.40 & 80.79 & 54.99  \\
                         & CMLt/\% & 70.19 & 38.18 & 65.81 & 33.04 \\
                         & AMLt/\% & 78.24 & 56.88 & 73.72 & 48.19 \\
    \hline
    \multirow{3}{*}{$\infty$} & F1/\% & 83.71 & 60.24 & 82.87 & 57.77 \\
                              & CMLt/\% & 70.16 & 41.87 & 68.78 & 37.64  \\
                              & AMLt/\% & 79.01 & 60.41 & 77.07 & 53.73 \\
    \hline
\end{tabular}

\label{tab:latency_1}
\end{center}
\end{table}

\subsubsection{Comparison on different datasets}

\begin{figure}[t]
\centering
{\includegraphics[width=1.\linewidth]{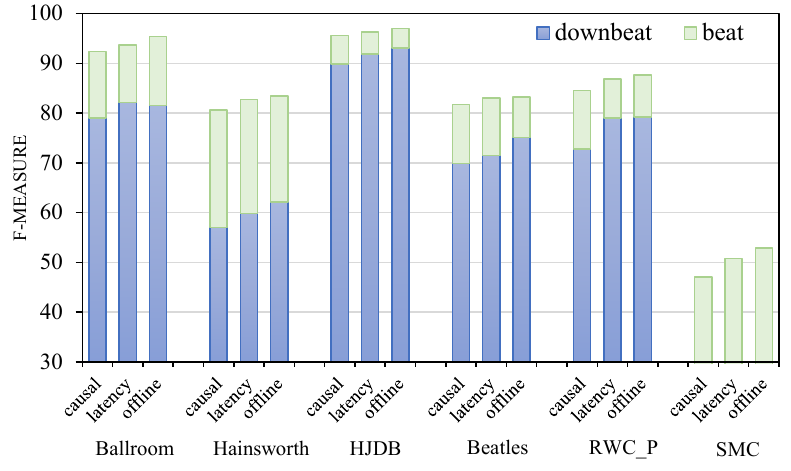}}
\caption{Test set results in seen datasets using 8-fold validation. RWC\_ P refers to \textit{RWC-Popular} dataset.}
\label{fig:diff_dataset}
\end{figure}

We compare the performance of the \textit{LC-beating} model over multiple seen datasets to the models with causal and offline inference modes using 8-fold validation. We use the F-Measure as the metric and the results are shown in Fig. \ref{fig:diff_dataset}. We use LC-TCN with the latency step of 4 in each layer for the balance between performance and latency. The total latency of the model is 47 frames (0.47s), in which 2 frames are from the encoder part, 40 frames are from the backbone part and 5 frames are from the post-processing method. 
It can be noticed that in most cases, the proposed LC-TCN outperforms the causal baseline and is close to the offline model. On \textit{Ballroom} dataset, LC-TCN even outperforms the offline model on downbeat metric.

\subsubsection{Comparison with previous works}

Based on the results of the previous subsections, we choose the LC-TCN and LC-DSAN models with a latency step of 4 to compare to the existing SOTA methods\cite{22Heydari, ibt, BeatNet}. 
In addition, we reproduce the current SOTA methods\cite{22Heydari,BeatNet} using SPF as the post-processing method under our experimental conditions, which is denoted as \emph{CRNN + SPF} in the table. As can be seen from Table \ref{tab:sota}, the latency-controlled dilated models significantly outperform the current SOTA models. LC-TCN achieves the highest performance, with a relative improvement of 9.57\% and 13.86\% compared to CRNN-SPF.
And the F-Measure result of LC-DSAN is 82.17\% and 55.33\%, which is slightly lower than those of LC-TCN. As can be seen from the RTF metric, the proposed models meet the real-time requirements ($RTF<=1$), with an 
improvement in inference speed compared to the CRNN-based model.

\begin{table}[t]
\begin{center}
\caption{F-Measure(\%) and RTF metrics of several online beat and downbeat tracking methods on \textit{GTZAN} dataset. } 
\begin{tabular}{c|c c|c}
  \hline
  Method & Beat & Downbeat & RTF  \\
  \hline
  IBT\cite{ibt} & 68.99 & - & - \\
  BeatNet\cite{BeatNet} & 75.44 & 46.49 & -  \\
  Heydari\cite{22Heydari} & 76.48 & 42.57 & -  \\
  CRNN + SPF & 74.76 & 43.37 & 0.0079  \\
  LC-TCN + SPF & \textbf{84.33} & \textbf{57.23} & \textbf{0.0012}  \\
  LC-DSAN + SPF & 82.17 & 55.33 & 0.0022  \\
  \hline
\end{tabular}

\label{tab:sota}
\end{center}
\end{table}

\section{Conclusion}
In this paper, we propose \textit{LC-Beating}, a latency-controlled mechanism for online beat and downbeat tracking task. The experimental results presented in our paper demonstrate the effectiveness of the proposed mechanism, showing significant improvements in beat and downbeat tracking performance compared to the former models under limited latency conditions. It achieves an F-Measure of 84.33\% for beat tracking and 57.23\% for downbeat tracking with an online latency of 0.47s. 

Although the proposed latency-controlled mechanism performs well in online beat and downbeat tracking tasks, it still has some problems. We find that the performance improvement is not significant under a relatively low-latency condition. We will further explore the method to reduce the latency while maintaining high performance. We will also explore its application to other tasks in the audio domain.

\section*{Acknowledgment}

This work was supported by National Key R\&D Program of China(2019YFC1711800), NSFC(61671156).

\vspace{12pt}

\bibliographystyle{IEEEbib}

\bibliography{bibfile}

@INPROCEEDINGS{22Heydari,  
author={Heydari, Mojtaba and McCallum, Matthew and Ehmann, Andreas and Duan, Zhiyao},  
booktitle={Proc. ICASSP},   
title={A Novel 1D State Space for Efficient Music Rhythmic Analysis},   
year={2022},  
}

@inproceedings{22Zhao,
  author    = {Jingwei Zhao and
               Gus Xia and
               Ye Wang},
  title     = {Beat Transformer: Demixed Beat and Downbeat Tracking with Dilated
               Self-Attention},
  booktitle={Proc. ISMIR},
  year      = {2022},
}

@inproceedings{BeatNet,
title = {BeatNet: CRNN and Particle Filtering for Online Joint Beat Downbeat and Meter Tracking},
author = {Heydari, Mojtaba and Cwitkowitz, Frank and Duan, Zhiyao},
booktitle={Proc. ISMIR},
year = {2021},
}

@inproceedings{bock2020,
  title={Deconstruct, Analyse, Reconstruct: How to improve Tempo, Beat, and Downbeat Estimation},
  author={B{\"o}ck, Sebastian and Davies, Matthew EP},
  booktitle={Proc. ISMIR},
  pages={574--582},
  year={2020}
}

@inproceedings{hung2022,
  title={Modeling beats and downbeats with a time-frequency Transformer},
  author={Hung, Yun-Ning and Wang, Ju-Chiang and Song, Xuchen and Lu, Wei-Tsung and Won, Minz},
  booktitle={Proc. ICASSP},
  year={2022},
  organization={IEEE}
}

@inproceedings{schluter2014improved,
  title={Improved musical onset detection with convolutional neural networks},
  author={Schl{\"u}ter, Jan and B{\"o}ck, Sebastian},
  booktitle={Proc. ICASSP},
  year={2014},
}

@inproceedings{madmom,
  title={Madmom: A new python audio and music signal processing library},
  author={B{\"o}ck, Sebastian and Korzeniowski, Filip and Schl{\"u}ter, Jan and Krebs, Florian and Widmer, Gerhard},
  booktitle={Proc. ACM MM},
  pages={1174--1178},
  year={2016}
}

@article{hainsworth,
  title={Techniques for the automated analysis of musical audio},
  author={Hainsworth, Stephen Webley},
  year={2003},
  publisher={Citeseer}
}

@article{ballroom,
  title={An experimental comparison of audio tempo induction algorithms},
  author={Gouyon, Fabien and Klapuri, Anssi and Dixon, Simon and Alonso, Miguel and Tzanetakis, George and Uhle, Christian and Cano, Pedro},
  journal={TASLP},
  volume={14},
  number={5},
  pages={1832--1844},
  year={2006},
}

@article{rwc,
  title={RWC music database: Music genre database and musical instrument sound database},
  author={Goto, Masataka and Hashiguchi, Hiroki and Nishimura, Takuichi and Oka, Ryuichi},
  year={2003},
  publisher={Johns Hopkins University}
}

@article{beatles,
  title={Evaluation methods for musical audio beat tracking algorithms},
  author={Davies, Matthew EP and Degara, Norberto and Plumbley, Mark D},
  journal={Queen Mary University of London, Centre for Digital Music, Tech. Rep. C4DM-TR-09-06},
  year={2009},
  publisher={Citeseer}
}

@inproceedings{HJDB,
  title={One in the Jungle: Downbeat Detection in Hardcore, Jungle, and Drum and Bass},
  author={Hockman, Jason and Davies, Matthew EP and Fujinaga, Ichiro},
  booktitle={Proc. ISMIR},
  pages={169--174},
  year={2012}
}

@article{smc,
  title={Selective sampling for beat tracking evaluation},
  author={Holzapfel, Andre and Davies, Matthew EP and Zapata, Jos{\'e} R and Oliveira, Jo{\~a}o Lobato and Gouyon, Fabien},
  journal={TASLP},
  volume={20},
  number={9},
  pages={2539--2548},
  year={2012},
}

@article{gtzan,
  title={Musical genre classification of audio signals},
  author={Tzanetakis, George and Cook, Perry},
  journal={IEEE Transactions on speech and audio processing},
  volume={10},
  number={5},
  pages={293--302},
  year={2002},
}

@inproceedings{adam,
  author={Kingma, Diederik P and Ba, Jimmya},
  title= {Adam: {A} Method for Stochastic Optimization},
  booktitle={Proc. ICLR},
  year={2015}
}

@inproceedings{bock2019,
  title={Multi-Task Learning of Tempo and Beat: Learning One to Improve the Other},
  author={B{\"o}ck, Sebastian and Davies, Matthew EP and Knees, Peter},
  booktitle={Proc. ISMIR},
  pages={486--493},
  year={2019}
}

@inproceedings{davies2019,
  title={Temporal convolutional networks for musical audio beat tracking},
  author={Matthew Davies, EP and B{\"o}ck, Sebastian},
  booktitle={Proc. EUSIPCO},
  pages={1--5},
  year={2019},
}

@inproceedings{transcription1,
  title={The sousta corpus: Beat-informed automatic transcription of traditional dance tunes},
  author={Holzapfel, Andre and Benetos, Emmanouil},
  booktitle={Proc. ISMIR},
  pages={531--537},
  year={2016}
}

@inproceedings{transcription2
,
  title={Drum Transcription via Joint Beat and Drum Modeling Using Convolutional Recurrent Neural Networks},
  author={Vogl, Richard and Dorfer, Matthias and Widmer, Gerhard and Knees, Peter},
  booktitle={Proc. ISMIR},
  pages={150--157},
  year={2017}
}

@inproceedings{structure1,
  title={Music Structure Analysis Based on an LSTM-HSMM Hybrid Model.},
  author={Shibata, Go and Nishikimi, Ryo and Yoshii, Kazuyoshi},
  booktitle={Proc. ISMIR},
  pages={23--29},
  year={2020}
}

@inproceedings{accompaniment,
  title={Beat tracking towards automatic musical accompaniment},
  author={Davies, Matthew EP and Brossier, Paul M and Plumbley, Mark D},
  booktitle={Proc. AES Convention 118},
  year={2005},
}

@inproceedings{bock_librosa,
  title={Evaluating the Online Capabilities of Onset Detection Methods},
  author={B{\"o}ck, Sebastian and Krebs, Florian and Schedl, Markus},
  booktitle={Proc. ISMIR},
  pages={49--54},
  year={2012}
}

@article{ellis2007beat,
  title={Beat tracking by dynamic programming},
  author={Ellis, Daniel PW},
  journal={Journal of New Music Research},
  volume={36},
  number={1},
  pages={51--60},
  year={2007},
}

@inproceedings{peeters2009beat,
  title={Beat-tracking using a probabilistic framework and linear discriminant analysis},
  author={Peeters, Geoffroy},
  booktitle={Proc. DAFx},
  pages={313--320},
  year={2009}
}

@article{oord2016wavenet,
  title={Wavenet: A generative model for raw audio},
  author={Oord, Aaron van den and Dieleman, Sander and Zen, Heiga and Simonyan, Karen and Vinyals, Oriol and Graves, Alex and Kalchbrenner, Nal and Senior, Andrew and Kavukcuoglu, Koray},
  journal={arXiv preprint arXiv:1609.03499},
  year={2016}
}

@inproceedings{pandey2019tcnn,
  title={TCNN: Temporal convolutional neural network for real-time speech enhancement in the time domain},
  author={Pandey, Ashutosh and Wang, DeLiang},
  booktitle={Proc. ICASSP},
  year={2019},
}

@inproceedings{zhang2016highway,
  title={Highway long short-term memory rnns for distant speech recognition},
  author={Zhang, Yu and Chen, Guoguo and Yu, Dong and Yao, Kaisheng and Khudanpur, Sanjeev and Glass, James},
  booktitle={Proc. ICASSP},
  year={2016},
}

@inproceedings{wu2020streaming,
author = {Wu, Chunyang and Wang, Yongqiang and Shi, Yangyang and Yeh, Ching-Feng and Zhang, Frank},
booktitle={Proc. Interspeech},
year = {2020},
pages = {2132-2136},
title = {Streaming Transformer-Based Acoustic Models Using Self-Attention with Augmented Memory},
}

@inproceedings{shi2021emformer,
  title={Emformer: Efficient memory transformer based acoustic model for low latency streaming speech recognition},
  author={Shi, Yangyang and Wang, Yongqiang and Wu, Chunyang and Yeh, Ching-Feng and Chan, Julian and Zhang, Frank and Le, Duc and Seltzer, Mike},
  booktitle={Proc. ICASSP},
  year={2021},
}

@inproceedings{chen2021developing,
  title={Developing real-time streaming transformer transducer for speech recognition on large-scale dataset},
  author={Chen, Xie and Wu, Yu and Wang, Zhenghao and Liu, Shujie and Li, Jinyu},
  booktitle={Proc. ICASSP},
  year={2021},
}

@inproceedings{bock2011enhanced,
  title={Enhanced beat tracking with context-aware neural networks},
  author={B{\"o}ck, Sebastian and Schedl, Markus},
  booktitle={Proc. DAFx},
  pages={135--139},
  year={2011}
}

@phdthesis{autoannot,
  author = {Paul M. Brossier},
  title = {Automatic Annotation of Musical Audio for Interactive Applications},
  school = {Queen Mary, University of London},
  year = {2007}
}

@article{obtain,
  title={OBTAIN: Real-time beat tracking in audio signals},
  author={Mottaghi, A and Behdin, K and Esmaeili, A and Heydari, M and Marvasti, F},
  journal={International Journal of Signal Processing Systems},
  pages={123--129},
  year={2017}
}

@inproceedings{ibt,
  title={IBT: A Real-time Tempo and Beat Tracking System},
  author={Oliveira, Joao Lobato and Gouyon, Fabien and Martins, Luis Gustavo and Reis, Luis Paulo},
  booktitle={Proc. ISMIR},
  pages={291--296},
  year={2010}
}

@inproceedings{xue2017improving,
  title={Improving latency-controlled BLSTM acoustic models for online speech recognition},
  author={Xue, Shaofei and Yan, Zhijie},
  booktitle={Proc. ICASSP},
  year={2017},
}

@inproceedings{huang2019utterance,
  title={Utterance-level permutation invariant training with latency-controlled BLSTM for single-channel multi-talker speech separation},
  author={Huang, Lu and Cheng, Gaofeng and Zhang, Pengyuan and Yang, Yi and Xu, Shumin and Sun, Jiasong},
  booktitle={Proc. APSIPA ASC},
  pages={1256--1261},
  year={2019},
}

\end{document}